\documentclass[aps,prl,reprint,twocolumn,amsmath,amssymb,floatfix,superscriptaddress,nofootinbib]{revtex4-2}
\usepackage{graphicx}\usepackage{bm}

\usepackage{booktabs,placeins}
\usepackage[hidelinks]{hyperref}

\begin{document}

\title{Identical Quasinormal Modes of Different Black Holes via Flavor Duality}
\author{Fran Globlek}
\email{fran.globlek@fer.unizg.hr}
\affiliation{University of Zagreb, Faculty of Electrical Engineering and Computing, Zagreb, Croatia}
\date{December 27, 2026}

\begin{abstract}
Quasinormal modes are used to identify black holes. We show that two different black holes can have exactly the same modes. The wave equation is the quantum Seiberg-Witten curve of SU(2) gauge theory with three flavors: the two horizons and the long-range tail. We find its physical origin in string theory, where flavors are charges of a closed string. Exchanging flavors keeps the modes but turns Reissner-Nordstr\"om into Kaluza-Klein black holes, also for gravitational waves. By counting flavors we find novel pairs with rotation, acceleration or a cosmological constant. Kerr is its own partner.
\end{abstract}

\maketitle
\let\SMsavedaddcontentsline\addcontentsline\renewcommand{\addcontentsline}[3]{}

\emph{Introduction.}---Following a perturbation, a black hole radiates energy as damped gravitational waves at discrete quasinormal-mode frequencies~\cite{berti2009}. In general relativity, the spectra of uncharged black holes are governed solely by mass and spin, enabling black hole spectroscopy to probe the no-hair conjecture and potential deviations from the Kerr metric~\cite{dreyer2004,berti2006}. Whether the spectra of distinct spacetimes can coincide poses an inverse problem analogous to the ``shape-of-the-drum'' question~\cite{gordon1992} and comparisons across different metrics reported approximate agreement for a subset of modes~\cite{volkel2019}.

The modes also follow from instanton counting in SU(2) gauge theory with three flavors, allowing for their exact computation~\cite{aminov2022}. Here we identify the physical origin of this relation, which has until now been an open question~\cite{bianchi2022}. The flavor symmetries show the spectra can be invariant under nontrivial maps of the parameters in the radial equation. For instance, for Kerr black holes the modes stay the same if the masses of the flavors are exchanged~\cite{hatsuda2021,casals2022}. Similar equations exist for Kerr-Newman black holes~\cite{silva2025}. Some of the exchanged equations describe waves on an auxiliary spacetime~\cite{cvetic2020stability,whiting1989}. For Kerr-de Sitter it has the structure of a black hole~\cite{hollands2026}. An inversion of the radius relates extremal black holes with different charges~\cite{cvetic2020inversion}.

Our main result is that two different black holes can have exactly the same quasinormal modes, beyond these self-dual cases. The three flavors are the two horizons and the long-range tail of the black hole. Their exchange turns the Reissner-Nordstr\"om (RN) black hole into a Kaluza-Klein (KK) black hole and a Fourier transform relates their waves. We prove this for scalar, electromagnetic and gravitational waves. To our knowledge this duality has not been noted before. The same exchange pairs the extremal RN black hole with the Schwarzschild black hole in five dimensions, and their published frequencies already agree~\cite{onozawa1996,chen2026,han2026}. A recent proof shows that these two types of wave equations have the same modes~\cite{giorgi2026}.

\emph{Setup.}---We start with a massless scalar field on a black hole in four dimensions with outer and inner horizons at $r_+$ and $r_-$ and set $z=(r-r_-)/(r_+-r_-)$. After separation of variables the radial function $\phi$ obeys
\begin{equation}
\begin{aligned}
\left[z(z-1)\,\phi'\right]' + \Big[&\kappa^2 z^2 + (2\kappa\mu_3-\kappa^2)\,z + c \\
&+ \frac{\alpha_+^2}{z-1} - \frac{\alpha_-^2}{z}\Big]\phi = 0 .
\end{aligned}
\label{eq:radial}
\end{equation}
Here $\kappa=\omega(r_+-r_-)$ and the constant $c$ contains the angular eigenvalue. The two horizons enter through $\alpha_\pm=(\omega-m\Omega_\pm)/(4\pi T_\pm)$ with their temperatures $T_\pm=(r_+-r_-)/A_\pm$, areas $A_\pm$ and angular velocities $\Omega_\pm$ and with the azimuthal number $m$ of the wave. Outgoing waves behave as $\exp(i\kappa z)\,z^{i\mu_3-1}$, so $\mu_3$ describes the long-range tail of gravity. In addition we define
\begin{equation}
\mu_1 = \alpha_+ - \alpha_- , \qquad \mu_2 = \alpha_+ + \alpha_- .
\label{eq:masses}
\end{equation}
Equation~\eqref{eq:radial} is the quantum Seiberg-Witten curve of SU(2) gauge theory with three flavors~\cite{aminov2022}. The masses of the flavors are $\mu_1$, $\mu_2$ and $\mu_3$ up to a common factor. So two flavors belong to the horizons and the third belongs to the asymptotics at infinity.

For the RN black hole with mass $M$ and charge $Q$ the areas are $A_\pm=4\pi r_\pm^2$ and these parameters are
\begin{equation}
\begin{gathered}
\mu_1 = 2M\omega , \qquad \mu_2 = 2M'\omega , \qquad \mu_3 = 2M\omega , \\
M' = \frac{M^2-Q^2/2}{\sqrt{M^2-Q^2}} .
\end{gathered}
\label{eq:rn}
\end{equation}

\emph{Modes.}---Quasinormal modes fall into the outer horizon and leave at infinity. Following Leaver~\cite{leaver1985} we write
\begin{equation}
\phi = e^{i\kappa z}\, z^{\,i\mu_3-1+i\alpha_+}\,(z-1)^{-i\alpha_+}\sum_{n=0}^{\infty} a_n\left(\frac{z-1}{z}\right)^{n} .
\label{eq:leaver}
\end{equation}
Equation~\eqref{eq:radial} then gives the recurrence relation $A_na_{n+1}+B_na_n+C_na_{n-1}=0$ with
\begin{equation}
\begin{aligned}
A_{n-1}C_n = {}& n\,[n-i(\mu_1+\mu_2)]\,[n-i(\mu_1+\mu_3)] \\
&\times[n-i(\mu_2+\mu_3)] , \\
B_n = {}& {-2n^2}+2n\,(i\kappa-1+i\sigma_1)+\sigma_2 \\
&+(\kappa+i)\,\sigma_1+i\kappa-1+c+\kappa\mu_3 ,
\end{aligned}
\label{eq:recurrence}
\end{equation}
where $\sigma_1=\mu_1+\mu_2+\mu_3$ and $\sigma_2=\mu_1\mu_2+\mu_1\mu_3+\mu_2\mu_3$ are elementary symmetric polynomials. The quasinormal frequencies are the solutions of
\begin{equation}
B_0 = \cfrac{A_0C_1}{B_1-\cfrac{A_1C_2}{B_2-\cdots}} .
\label{eq:cf}
\end{equation}
This condition contains $A$ and $C$ only through the products in Eq.~\eqref{eq:recurrence}. It is symmetric in the three flavors if $\kappa$ and $c+\kappa\mu_3$ are fixed. Two black holes with equal $\kappa$ and equal $c+\kappa\mu_3$ therefore have the same quasinormal modes if their flavors differ only by a permutation. For Kerr this symmetry was proven in Ref.~\cite{casals2022}.

\emph{Waves.}---The duality also acts on the waves themselves. We show this for RN with $\Delta=r^2-2Mr+Q^2$. In the time coordinate $v$ that is regular at the outer horizon a wave $\exp(-i\omega v)\psi(r)$ with angular momentum $\ell$ obeys
\begin{equation}
(\Delta\psi')' - 2i\omega\,(r^2\psi'+r\psi) - \ell(\ell+1)\,\psi = 0 .
\label{eq:rnwave}
\end{equation}
The coefficients are polynomials of second degree in $r$. We take the Fourier transform
\begin{equation}
\psi(r) = \int dx\; e^{2i\omega x r}\,\chi(x) .
\label{eq:fourier}
\end{equation}
With a path from $x=1$ to infinity~\cite{SM} this gives another equation of second order,
\begin{equation}
\begin{aligned}
&\left[x(x-1)\chi'\right]' + 4i\omega M\,(x^2\chi'+x\chi) \\
&\quad - 4\omega^2Q^2x^2\chi - \ell(\ell+1)\,\chi = 0 .
\end{aligned}
\label{eq:transformed}
\end{equation}
Up to a phase factor in $\chi$ this equation is again of the form~\eqref{eq:radial}, now with $\mu_2$ and $\mu_3$ exchanged. Its horizons are at $x=1$ and $x=0$, so the transform exchanges the outer horizon and infinity and maps modes to modes. For Kerr a transform of this kind goes back to Whiting~\cite{whiting1989,petersen2026}.

\emph{Reason.}---The exchange of two flavors is an exchange of position and momentum. For wavelengths much shorter than the black hole we set $\psi=\exp(i\int p\,dr)$. Equation~\eqref{eq:rnwave} then becomes the mass shell
\begin{equation}
\begin{aligned}
&\Delta(r)\,p^2 - 2\omega r^2 p + L^2 = 0 , \qquad p = 2\omega x , \\
&(\bar z^2-1)(\bar x^2-1) = \frac{4}{\kappa}\left(\mu_1\bar z\bar x+\mu_2\bar x+\mu_3\bar z\right) + C ,
\end{aligned}
\label{eq:curve}
\end{equation}
where $p$ is the radial momentum and $L$ is the angular momentum. The second line is the same curve with $\bar z=2z-1$, $\bar x=2x-1$ and $C=4(c+\kappa\mu_3-\mu_1^2)/\kappa^2$. It has this form for every black hole with Eq.~\eqref{eq:radial}~\cite{SM}. The tail $\mu_3$ multiplies the position and $\mu_2$ multiplies the momentum, so an exchange of position and momentum exchanges these two flavors. The curve is the Seiberg-Witten curve of SU(2) with three flavors~\cite{seiberg1994,gaiotto2013}. The $\mu_i$ are the masses, $\kappa$ is the scale and $C$ is the modulus. Read over $r$ the curve belongs to the RN black hole and read over $p$ it belongs to its partner. To quantize the curve with $[r,p]=i$ we can set $p=-i\partial/\partial r$ or $r=i\partial/\partial p$. Up to the order of the operators this gives Eq.~\eqref{eq:rnwave} or Eq.~\eqref{eq:transformed}, and Eq.~\eqref{eq:fourier} relates the two.

\emph{Origin in string theory.}---RN and KK black holes belong to a family with four charges. In M-theory on $S^1\times T^2\times T^2\times T^2$ these are three stacks of M5-branes and momentum along $S^1$~\cite{klebanov1996}. Each stack fills $S^1$ and two of the three tori and sits at one point of space. RN has all four charges and the KK black hole has only the momentum. The excitations of the branes travel along $S^1$ to the left or right with the temperatures $T_L$ and $T_R$~\cite{cvetic1997}. A wave with $\omega r\ll\ell$ sees the region close to the branes as AdS$_3\times S^2$. Time, $S^1$ and the radius form AdS$_3$ and the sphere around the branes is $S^2$. The symmetry $\mathrm{SL}(2)\times\mathrm{SL}(2)\times\mathrm{SU}(2)$ of this space belongs to the left movers, the right movers and the rotations of space. The scalar wave is a massless closed string. For it Eq.~\eqref{eq:radial} takes the form $[L^2+(i\kappa/2)Y+c+\kappa\mu_3]\psi=0$, where $L^2$ is the common Casimir of the three groups and $Y$ comes from flat space. Both treat the three groups alike~\cite{SM}. The charges of the string under the three groups are the flavors. Without rotation they are $\mu_1=\omega/(4\pi T_L)$, $\mu_2=\omega/(4\pi T_R)$ and the tail $\mu_3=2M\omega$. So every black hole of the family gives the Hitchin system of SU(2) gauge theory with three flavors~\cite{gaiotto2013,SM}. A flavor of the branes can now trade places with the tail. For the wave this is the exchange of position and momentum in Eq.~\eqref{eq:curve}. For the black hole it is an exchange of boosts. In type IIB variables the charges are boosts of the left and right moving modes of the string on $S^1$ and on a circle $\tilde S^1$ from one of the tori. Without rotation the tail is $\mu_3=(\kappa/2)(\cosh\delta_1^L\cosh\delta_1^R+\cosh\delta_2^L\cosh\delta_2^R)$, where 1 and 2 stand for $S^1$ and $\tilde S^1$, and $\mu_2$ is the same with $\delta_1^R$ and $\delta_2^R$ exchanged~\cite{SM}. So the right moving modes trade circles. The equation keeps its form but the branes and the momentum are rearranged into another black hole~\cite{SM}.

\emph{Counting rule.}---The exchange of flavors also works for other black holes. The outer and the inner horizon count as one flavor each. At zero temperature they coincide and count as one flavor together. The tail of flat space in four dimensions counts as one flavor. The radial equation has two ends and each end holds at most two flavors. The duality keeps the number of flavors and changes their places. Table~\ref{tab:cases} in the End Matter lists 20 cases, from the BTZ black hole in three dimensions to M-branes in eleven.\nocite{banados1992} Round black holes in more than five dimensions have no partner of this kind because the transformed equation has an order above two~\cite{SM}.

\emph{Reissner-Nordstr\"om and Kaluza-Klein.}---The flavors of RN are given in Eq.~\eqref{eq:rn}. The exchange of $\mu_2$ and $\mu_3$ leads to a black hole with $\mu_1=\mu_2=2M\omega$ at the horizons and $\mu_3=2M'\omega$ in the tail. The tail shows that its mass is $M'$. The equal flavors at the horizons give $\alpha_-=0$, so the inner horizon has zero area. The outer horizon has the temperature $1/(8\pi M)$. KK black holes~\cite{gibbons1988} are Schwarzschild black strings in five dimensions that move along the fifth dimension. They have two parameters and their inner horizon always has zero area. For a string with the rest mass $m_0$ and the boost $b$ the mass is $m_0(1+\cosh^2 b)/2$ and the temperature is $1/(8\pi m_0\cosh b)$. The mass $M'$ and the temperature $1/(8\pi M)$ give $m_0=\sqrt{M^2-Q^2}$ and $\cosh b=M/m_0$. The charge comes from the momentum along the fifth dimension and is $m_0\sinh b\cosh b=MQ/m_0$. So the partner is the KK black hole with
\begin{equation}
\begin{gathered}
M' = \frac{M^2-Q^2/2}{\sqrt{M^2-Q^2}} , \qquad Q' = \frac{MQ}{\sqrt{M^2-Q^2}} , \\
T' = \frac{1}{8\pi M} .
\end{gathered}
\label{eq:partner}
\end{equation}
Equation~\eqref{eq:transformed} is its wave equation. Both black holes have
\begin{equation}
\begin{gathered}
\kappa = 2\omega\sqrt{M^2-Q^2} , \\
c+\kappa\mu_3 = (8M^2-2Q^2)\,\omega^2-\ell(\ell+1) .
\end{gathered}
\label{eq:kappac}
\end{equation}
This proves the duality for the scalar field. The branes show how RN turns into the KK black hole. RN has momentum along $S^1$ and three stacks of M5-branes and the four charges are equal up to signs. In type IIB variables this is a boost $b$ of the left movers on $S^1$ and of the right movers on $\tilde S^1$~\cite{SM}. The exchange swaps the right movers of the two circles. Then left and right movers on $S^1$ have the same boost $b$, which is pure momentum along $S^1$. The M5-branes belong to the difference of the two boosts on $S^1$ and to the boosts on $\tilde S^1$. Both are zero now. So the partner has no M5-branes and is the KK black hole with $S^1$ as the fifth dimension. The same step turns a black hole with momentum along $S^1$ and one stack of M5-branes into one with four charges that are equal in pairs up to signs~\cite{SM}.

Gravitational and electromagnetic waves on RN are coupled. A constant rotation decouples them. The same is true for the axial waves on the KK black hole~\cite{pope2024}. Each decoupled equation has one additional singular point. Its solutions have no logarithm there, so it does not count as a flavor~\cite{SM}. The transform~\eqref{eq:fourier} then relates derivatives of the two waves~\cite{SM}. All gravitational and electromagnetic modes of RN are therefore also modes of the KK black hole. This is closely related to a known duality of linear systems~\cite{harnad1994}. The KK black hole has three additional sets of polar modes. RN also has them if its electric and magnetic charges are equal. Both black holes are then solutions of pure gravity in five dimensions~\cite{gibbons1988}. We find that the modes agree for all five polarizations of the gravitational wave. For the additional polar modes this result is numerical~\cite{SM}. Table~\ref{tab:modes} gives examples. The greybody factors $\Gamma$ of the two black holes are different but $\Gamma/(1-\exp(-\omega/T))$ is the same~\cite{SM}.

\setcounter{table}{1}
\begin{table}[!tbp]
\caption{Lowest quasinormal frequencies of RN with $Q^2=3M^2/4$ and of the KK black hole with $M'=5M/4$ and $Q'=\sqrt3\,M$. The wave equations of the two black holes give the same values in all digits. The names of the waves refer to the limit $Q=0$.}
\label{tab:modes}
\begin{ruledtabular}
\begin{tabular}{lcc}
Wave & $\ell$ & $M\omega$\\
\colrule
Scalar & 1 & $0.3459635218-0.0981316170i$\\
Scalar & 2 & $0.5708781946-0.0975066166i$\\
Gravitational & 2 & $0.4088596000-0.0889830966i$\\
Electromagnetic & 2 & $0.6001904311-0.0984753354i$\\
\end{tabular}
\end{ruledtabular}
\end{table}

\emph{Rotation.}---The scalar wave equation also separates for rotating black holes with four charges~\cite{cvetic1996,chow2014}. We find
\begin{equation}
\mu_1 = 2\omega\,\frac{J}{a} , \qquad \mu_3 = 2\omega M ,
\label{eq:rotmu}
\end{equation}
where $a$ is the rotation parameter. The flavor $\mu_2$ contains the azimuthal number and stays at the horizons. The exchange of $\mu_1$ and $\mu_3$ leads to a black hole of the same family with the same $a$ and with
\begin{equation}
M' = \frac{J}{a} , \qquad J' = aM .
\label{eq:rotpartner}
\end{equation}
So the duality exchanges the mass and the angular momentum. In string theory this comes from a rotation that turns mass into NUT charge~\cite{SM}. Kerr and Kerr-Newman black holes have $J=aM$ and are their own partners. The rotating KK black hole has a different partner. It is the rotating KK black hole with equal electric and magnetic charge~\cite{larsen2000}. Without rotation its metric is the one of RN. In the static case $\mu_2$ can also trade places with $\mu_3$. So up to three static black holes share their modes, and the three flavors are $2\omega$ times their masses~\cite{SM}. For RN two of these masses are equal. The branes show both facts. Kerr-Newman has four equal boosts, so the right movers on $S^1$ and $\tilde S^1$ have no boost and their exchange changes nothing. Kerr has no branes at all. The rotating KK black hole has only momentum along $S^1$, so left and right movers on $S^1$ have the same boost $b$. The exchange moves the right moving boost to $\tilde S^1$. This gives the boost $b/2$ for the momentum and for two stacks of M5-branes and the boost $-b/2$ for the third stack, so all four charges are equal up to signs~\cite{SM}.

For a field of spin $s$ on Kerr we find $\mu_1=2M\omega-is$ and $\mu_3=2M\omega+is$. The exchange reverses the spin~\cite{casals2022}. For every frequency the transform~\eqref{eq:fourier} then maps the solution of spin $-s$ that is ingoing at the horizon to the solution of spin $s$ that is outgoing at infinity~\cite{SM}. The coupled gravitational and electromagnetic waves on Kerr-Newman were separated only recently~\cite{hintz2026}. We find that the exchange reverses their spin as well~\cite{SM}. So Kerr-Newman is its own partner also for these waves, and both spins have the same modes in agreement with Ref.~\cite{kubota2026}.

\emph{Cosmological constant.}---For $\Lambda>0$ the radial equation has four flavors. The partner of the RN-de Sitter black hole is a charged black hole in a theory with the dilaton potential $2\Lambda\cosh(2\varphi/\sqrt3)$~\cite{gao2004}. It has the same $\Lambda$ and its parameters $M'$ and $Q'$ are again given by Eq.~\eqref{eq:partner}. This partner exists only for $Q<M$~\cite{SM}. We prove this for gravitational and electromagnetic waves and for a scalar field with the mass term $V/3$~\cite{SM}. Here $V$ is the dilaton potential and $V=2\Lambda$ for RN-de Sitter. The kernel of the transform is then a power instead of an exponential.

\emph{Acceleration.}---Accelerating black holes also have four flavors because an acceleration horizon takes the place of the cosmological horizon. The partner of the accelerating RN black hole is the accelerating KK black hole~\cite{dowker1994}. We prove this for a massless scalar field and $m=0$~\cite{SM}. In string theory the branes are the same as above and only the flat space around them is replaced by an acceleration horizon. So the exchange again leaves only the momentum along $S^1$. The radial equation is the one of RN-de Sitter with another angular eigenvalue~\cite{SM}. So the radial equation for $\Lambda>0$ also appears in string theory.

\emph{Five dimensions.}---The gravitational field of a black hole in five dimensions falls off faster and has no $1/r$ tail. The Schwarzschild black hole in five dimensions therefore has two flavors near the black hole and none in the far region. The extremal 4D RN black hole of mass $M$ also has two flavors but one at each end. It is the partner of the five-dimensional Schwarzschild black hole of radius $4M$. In string theory extremal RN has four equal charges and $T=0$. Its partner is the 5D black hole with three charges, which are all zero here~\cite{SM}. Published frequencies confirm this. The gravitational mode of extremal RN with $\ell=2$ is $M\omega=0.4313408-0.0834603i$~\cite{onozawa1996,chen2026}. Four times this value is $1.725363-0.333841i$. This is the published frequency of the gravitational vector mode with $\ell=3$ in five dimensions, in units of the inverse horizon radius~\cite{han2026}. In general $\ell$ becomes $2\ell-1$ for gravitational waves and $2\ell$ for scalar waves, so the black hole in five dimensions has additional modes~\cite{SM}.

\emph{Discussion.}---The quasinormal modes alone do not identify a black hole. This holds even within one theory because RN and KK black holes can both be solutions of pure gravity in five dimensions~\cite{gibbons1988}. Only if the type of the black hole is known do the modes with large $\ell$ fix its mass and its charge~\cite{SM}. An RN black hole and its partner differ in mass, charge, temperature $T$ and entropy $S$ but $TS$ and $M+1/(4\pi T)$ are the same. Kerr is its own partner, so the duality does not affect the measurement of its mass and its spin. Results such as mode stability carry over from one black hole to its partner.

The result matters for observations. Black hole spectroscopy tests whether several modes of a ringdown signal belong to one black hole~\cite{dreyer2004,berti2006,lvk2026}. It also bounds the charge, which may belong to a new field such as a dark photon~\cite{carullo2022}. All modes of an RN black hole also fit a KK black hole with a different mass and charge, so more of these modes do not help. The shadow~\cite{kocherlakota2021} does not help either because its size follows from the curve~\eqref{eq:curve}, which both black holes share. One needs an independent measurement of the mass, for example from distant orbits, or one of the additional polar modes. For small charges the two masses differ only by the factor $1+Q^4/(8M^4)$. At the bound $Q=0.33M$ for the remnant of GW150914~\cite{carullo2022} this is less than 0.2\%, which present detectors cannot resolve. The remnant rotates, so this is only an estimate. The duality is also useful. Equation~\eqref{eq:partner} gives the modes of KK black holes from those of RN, and each pair is an exact test for codes that compute modes beyond general relativity.

The exchange of flavors is a symmetry of the gauge theory. It belongs to the Weyl group of the flavor symmetry, which is $A_3$ for three flavors and $D_4$ for four flavors~\cite{seiberg1994}. The affine extensions of these groups are the symmetries of the Painlev\'e equations V and VI~\cite{noumi1998}. For Painlev\'e VI our exchange is a symmetry found by Okamoto and its integral transform is known for Heun's equation~\cite{takemura2009}. Known relations between extremal black holes~\cite{couch1984,cvetic2020inversion} and between M2-branes and M5-branes~\cite{gubser1998} follow the same counting rule.

The duality has limits. In four-dimensional anti-de Sitter space the transform does not keep the usual boundary condition~\cite{SM}. For gravitational waves on rotating charged black holes other than Kerr-Newman we can show the duality only for short waves~\cite{SM}. The string theory argument covers only scalar waves at low energy and the exchange is in general not a symmetry of the full string theory~\cite{SM}. The duality also relates linear waves and not the black holes themselves. If an RN black hole absorbs a neutral wave its mass grows and its charge stays the same. According to Eq.~\eqref{eq:partner} the charge of the partner would have to change, but a neutral wave cannot cause this. The argument does not apply to black holes that are their own partners, so a nonlinear version for Kerr remains an open question.

\begin{acknowledgments}
The author would like to thank E.~Mukoseeva and A.M.~Magee for discussions and comments. We used AI assistants (Claude, Opus 5.6, Anthropic) to help with derivations, write and review code, and draft and proofread the text. The author checked any such results and edited any text and takes full responsibility for the content.
\end{acknowledgments}

\bibliography{refs_arxiv}

\onecolumngrid
\bigskip
\section*{End Matter}

\setcounter{table}{0}
\begin{table}[!htbp]
\caption{Examples for the number and the place of the flavors. A star marks the pairs that also hold for gravitational waves. The other pairs hold for scalar waves. For $\Lambda>0$ the far region contains the cosmological horizon and the fourth zero of the metric function. For accelerating black holes an acceleration horizon takes the place of the cosmological horizon. The branes have $T=0$ and their count follows from the radial equation. The BTZ black hole has a boundary instead of a far region and no flavor can be exchanged. The maps are given in the Supplemental Material~\cite{SM} and in the cited references.}
\label{tab:cases}
\begin{ruledtabular}
\begin{tabular}{lccp{6.1cm}}
Black hole, string or brane & \shortstack{Flavors\\near the\\black hole} & \shortstack{Flavors\\in the\\far region} & Partner\\
\colrule
Schwarzschild*, Kerr*~\cite{casals2022}, Kerr-Newman*, Kerr-Sen & 2 & 1 & Themselves\\
RN* & 2 & 1 & KK black hole\\
Black string in 5D that moves along itself* & 2 & 1 & RN\\
Black hole with two charges & 2 & 1 & Black hole with four charges that are equal in pairs\\
Rotating black hole with four charges & 2 & 1 & The same family, Eq.~\eqref{eq:rotpartner}\\
RN-de Sitter with $Q<M$* & 2 & 2 & KK black hole with the same $\Lambda$\\
RN-de Sitter with $Q=M$* & 2 & 2 & Schwarzschild-de Sitter in 5D\\
Kerr-de Sitter & 2 & 2 & Auxiliary spacetime with the structure of a black hole~\cite{hollands2026}\\
Accelerating RN, $m=0$~\cite{dowker1994} & 2 & 2 & Accelerating KK black hole~\cite{dowker1994}\\
Extremal RN* & 1 & 1 & Schwarzschild in 5D, or itself~\cite{couch1984}\\
4D black hole with four charges, $T=0$ & 1 & 1 & 5D black hole with three charges and $T>0$, or the same family~\cite{cvetic2020inversion}\\
Schwarzschild in 5D* & 2 & 0 & Extremal RN\\
5D black hole or 6D black string with three charges & 2 & 0 & 4D black hole with four charges, $T=0$\\
5D black hole with two equal spins & 2 & 0 & Rotating 4D black hole with four charges, $T=0$\\
5D black hole with three charges, $T=0$ & 1 & 0 & 5D string with three charges, $T=0$\\
M2-brane & 1 & 0 & M5-brane~\cite{gubser1998}\\
Fundamental string or D1-brane in 10D & 1 & 0 & D4-brane\\
D3-brane & 0 & 0 & Itself~\cite{gubser1998}\\
6D string with two charges, $T=0$ & 0 & 0 & Itself\\
BTZ black hole in 3D~\cite{banados1992} & 2 & No far region & None\\
\end{tabular}
\end{ruledtabular}
\end{table}

\clearpage
\onecolumngrid
\setcounter{equation}{0}\setcounter{figure}{0}\setcounter{table}{0}\setcounter{section}{0}\setcounter{footnote}{0}
\renewcommand{\theequation}{S\arabic{equation}}
\renewcommand{\thefigure}{S\arabic{figure}}
\renewcommand{\thetable}{S\arabic{table}}
\renewcommand{\thesection}{S\arabic{section}}
\renewcommand{\thesubsection}{\thesection.\arabic{subsection}}
\renewcommand{\theHequation}{S\arabic{equation}}\renewcommand{\theHtable}{S\arabic{table}}\renewcommand{\theHsection}{S\arabic{section}}
\setcounter{secnumdepth}{2}\setcounter{tocdepth}{2}
\let\addcontentsline\SMsavedaddcontentsline

\begin{center}
{\large\bfseries Supplemental Material}\\[6pt]
{\bfseries Identical Quasinormal Modes of Different Black Holes via Flavor Duality}\\[4pt]
Fran Globlek
\end{center}
\bigskip

This Supplemental Material derives the results of the Letter. Equation numbers without an S refer to the Letter. A tilde marks the functions of the partner.

\tableofcontents

\section{Radial equation and modes}\label{sm:sec:modes}
\paragraph{Recurrence relation.} We insert Eq.~\eqref{eq:leaver} in Eq.~\eqref{eq:radial} and compare the powers of $(z-1)/z$. This gives $A_na_{n+1}+B_na_n+C_na_{n-1}=0$ with
\begin{equation}
A_n = (n+1)\,(n+1-2i\alpha_+) , \qquad C_n = \left[n-i(\mu_1+\mu_3)\right]\left[n-i(\mu_2+\mu_3)\right]
\label{sm:eq:ac}
\end{equation}
and with $B_n$ from Eq.~\eqref{eq:recurrence}. Since $2\alpha_+=\mu_1+\mu_2$ the product $A_{n-1}C_n$ is the one in Eq.~\eqref{eq:recurrence}.

\paragraph{Mode condition.} The wave in Eq.~\eqref{eq:leaver} falls into the horizon. It is also outgoing at infinity if the $a_n$ are the minimal solution of the recurrence relation~\cite{leaver1985}. This is the case if and only if Eq.~\eqref{eq:cf} holds.

\section{Transform of the scalar wave}\label{sm:sec:transform}
\paragraph{Derivation of Eq.~\eqref{eq:transformed}.} The kernel $K=\exp(2i\omega xr)$ satisfies
\begin{equation}
\begin{aligned}
&\left[\partial_r\Delta\,\partial_r - 2i\omega\,(r^2\partial_r + r)\right]K \\
&\quad = \left[\partial_x\,x(x-1)\,\partial_x - 4i\omega M\,(x^2\partial_x + x) - 4\omega^2Q^2x^2\right]K .
\end{aligned}
\label{sm:eq:kernel}
\end{equation}
We insert Eq.~\eqref{eq:fourier} in Eq.~\eqref{eq:rnwave}, use Eq.~\eqref{sm:eq:kernel} and integrate by parts. This gives Eq.~\eqref{eq:transformed}.

\paragraph{General form.} Let $N$ be the flavor that stays and $X$ the flavor that is exchanged with $\mu_3$. We write $N=\alpha_+-\varepsilon\alpha_-$ and $X=\alpha_++\varepsilon\alpha_-$ with $\varepsilon=1$ for $X=\mu_2$ and $\varepsilon=-1$ for $X=\mu_1$. The partner has the same $N$, $\kappa$ and $c+\kappa\mu_3$ but $X'=\mu_3$ and $\mu_3'=X$. We split off the phases
\begin{equation}
\phi = e^{-i\kappa z}\,(z-1)^{-i\alpha_+}\,z^{\,i\varepsilon\alpha_-}\,\psi(z) , \qquad \tilde\phi = e^{i\kappa x}\,(x-1)^{i\alpha_+'}\,x^{-i\varepsilon\alpha_-'}\,\chi(x) .
\label{sm:eq:phases}
\end{equation}
Then $\psi$ solves the equation of the first black hole if $\chi$ solves the equation of the partner and
\begin{equation}
\psi(z) = \int dx\; e^{2i\kappa xz}\,\chi(x) .
\label{sm:eq:general}
\end{equation}
For RN this is Eq.~\eqref{eq:fourier} with a factor $\exp(2i\omega r_-x)$ absorbed in $\chi$.

\paragraph{Modes.} The path starts at infinity where the integrand decreases, goes around $x=1$ and returns to infinity. If the integral from $x=1$ to infinity converges it differs from this one only by a constant factor. Let $\chi$ behave as $(x-1)^{-2i\alpha_+'}$ near $x=1$. This is the wave that falls into the horizon of the partner. At large $x$ it has an outgoing and an incoming part,
\begin{equation}
\chi \;\to\; \tilde A_{\rm out}\,x^{\,2i\varepsilon\alpha_- -1} + \tilde A_{\rm in}\,e^{-2i\kappa x}\,x^{-2i\alpha_+-1} .
\label{sm:eq:amplitudes}
\end{equation}
The region near $x=1$ gives $\psi$ the behavior $\exp(2i\kappa z)\,z^{2i\alpha_+'-1}$ at large $z$, which is an outgoing wave. The incoming part in Eq.~\eqref{sm:eq:amplitudes} gives a term $\tilde A_{\rm in}(z-1)^{2i\alpha_+}$, which is a wave that comes out of the horizon. So $\phi$ is a quasinormal mode if and only if $\tilde A_{\rm in}=0$. This is also the condition for a mode of the partner. We exclude the frequencies where $2i\alpha_+$ or $2i\alpha_+'$ is a positive integer because the ingoing wave is not unique there. For $m=0$ they lie on the negative imaginary axis.

\paragraph{Greybody factors.} We normalize the ingoing waves to $(z-1)^{-i\alpha_+}$ and $(x-1)^{-i\alpha_+'}$ at the horizons. Let $A_{\rm in}$ be the amplitude of $\exp(-i\kappa z)\,z^{-i\mu_3-1}$ at infinity. Equation~\eqref{sm:eq:amplitudes} and the conserved Wronskian give
\begin{equation}
\frac{A_{\rm in}}{\tilde A_{\rm in}} = \frac{\Gamma(1-2i\alpha_+)}{\Gamma(1-2i\alpha_+')}\,(-2i\kappa)^{2i(\alpha_+-\alpha_+')} ,
\label{sm:eq:ain}
\end{equation}
where $\Gamma$ is the gamma function. For real $\omega$ the greybody factor is $G=\alpha_+/(\kappa|A_{\rm in}|^2)$, which is called $\Gamma$ in the Letter. It satisfies
\begin{equation}
\frac{G}{1-e^{-(\omega-m\Omega_+)/T_+}} = \frac{\tilde G}{1-e^{-(\omega-m\Omega_+')/T_+'}} .
\label{sm:eq:greybody}
\end{equation}

\section{Gravitational and electromagnetic waves}\label{sm:sec:grav}
\paragraph{Equations.} The partner of RN has the metric~\cite{gao2004}
\begin{equation}
\begin{aligned}
&ds^2 = \sqrt{F}\left(-\frac{\tilde\Delta}{F}\,dt^2 + \frac{dy^2}{\tilde\Delta} + d\Omega^2\right) , \\
&F = y^3(y+q) , \qquad \tilde\Delta = y^2 - y_0\,y - \frac{\Lambda}{3}F
\end{aligned}
\label{sm:eq:metric}
\end{equation}
with $y_0=2(M^2-Q^2)^{1/2}$ and $q=4Q^2/y_0$. For $\Lambda=0$ the temperature $1/(4\pi[y_0(y_0+q)]^{1/2})$ and the mass $y_0/2+q/4$ fix $y_0$ and $q$. The charge $[q(y_0+q)]^{1/2}/2$ then follows and we get Eq.~\eqref{eq:partner}. For RN we have $\Delta=r^2-2Mr+Q^2-\Lambda r^4/3$. A constant rotation decouples the axial gravitational and electromagnetic waves~\cite{pope2024}. They satisfy
\begin{equation}
\begin{aligned}
&(\Delta\phi')' + \left[\frac{\omega^2r^4}{\Delta} - \ell(\ell+1) - \frac{2\Lambda}{3}r^2 + \frac{8M-\lambda}{r} - \frac{6Q^2}{r^2}\right]\phi = 0 , \\
&(\tilde\Delta\tilde\phi')' + \left[\frac{\omega^2F}{\tilde\Delta} - \ell(\ell+1) - \frac{\Lambda}{3}(2y^2+qy) + W\right]\tilde\phi = 0 , \\
&W = \frac{9y_0}{4y} + \frac{8q+7y_0-4\tilde\lambda}{4(y+q)} - \frac{3q(y_0+q)}{4(y+q)^2} + \frac{\Lambda q^2y}{12(y+q)} .
\end{aligned}
\label{sm:eq:axial}
\end{equation}
Here $\lambda=3M\mp[9M^2+4(\ell-1)(\ell+2)Q^2]^{1/2}$ and $\tilde\lambda=2M\lambda/y_0$. The upper sign belongs to the gravitational wave and the lower one to the electromagnetic wave. The equations are known for $\Lambda=0$~\cite{pope2024}, where the polar waves on RN have the same frequencies~\cite{berti2009}. We derived the terms with $\Lambda$ in the same way.

\paragraph{Map.} We first set $\Lambda=0$ and $x=y/y_0$ and split off the phases,
\begin{equation}
\begin{aligned}
&\phi = e^{-i\omega r_*}\,\psi(r) , \qquad \tilde\phi = e^{2i\omega M[x+\ln(x-1)]}\,\chi(x) , \\
&\eta = x^{3/2}(x+s)^{1/2}\,\chi(x) ,
\end{aligned}
\label{sm:eq:axialphases}
\end{equation}
where $r_*$ is the tortoise coordinate of RN and $s=q/y_0$. Then the two waves are related by
\begin{equation}
\frac{1}{r}\,\frac{d^2}{dr^2}\left(r^2\psi\right) = \int dx\; e^{2i\omega xr}\,H(x) , \qquad H = \frac{2Mx\,\eta' - (\lambda-4i\omega Q^2x)\,\eta}{x+s} .
\label{sm:eq:axialmap}
\end{equation}
The left side of Eq.~\eqref{sm:eq:axialmap} is regular at $r=0$ only if $\lambda^2-6M\lambda=4(\ell-1)(\ell+2)Q^2$. This is the equation that determines $\lambda$. The first line of Eq.~\eqref{sm:eq:axial} has a singular point at $r=0$ with the exponents $-2$ and $3$. Its solutions have no logarithm there if and only if $\lambda$ solves this equation or Eq.~\eqref{sm:eq:cubic}. So the point is not a flavor and the five values of $\lambda$ belong to the five polarizations of Sec.~\ref{sm:sec:fived}. On the KK black hole the point $y=-q$ has the exponents $-1/2$ and $3/2$ and also no logarithm.

\paragraph{Proof.} According to Eq.~\eqref{sm:eq:axialmap} $r^2\psi$ is proportional to the transform of $f=x^{-2}H'$. As in Sec.~\ref{sm:sec:transform} the equation of RN becomes
\begin{equation}
\begin{aligned}
&[x(x-1)f]''' + [(2x-1)f]'' - (\ell-1)(\ell+2)\,f' + 2i\omega\lambda\,f \\
&\quad + 4i\omega M\left[(x^2f)''+3(xf)'\right] - 4\omega^2Q^2\left[(x^2f)'+4xf\right] = 0 .
\end{aligned}
\label{sm:eq:third}
\end{equation}
The equation of the partner is
\begin{equation}
\begin{aligned}
&x(x-1)\,\eta'' + \left[2-x-\frac{x(x-1)}{x+s}\right]\eta' \\
&\quad + 4i\omega M\left[x^2\eta' - \frac{x}{2}\left(1+\frac{x}{x+s}\right)\eta\right] \\
&\quad - \left[(\ell-1)(\ell+2)+\frac{\tilde\lambda}{y_0(x+s)}+4\omega^2Q^2x^2\right]\eta = 0 .
\end{aligned}
\label{sm:eq:eta}
\end{equation}
We insert $f$ in Eq.~\eqref{sm:eq:third} and eliminate the higher derivatives of $\eta$ with Eq.~\eqref{sm:eq:eta}. The result vanishes for all parameters. Near $x=1$ and for the incoming wave at large $x$ Eq.~\eqref{sm:eq:axialmap} gives the same $\psi$ as Eq.~\eqref{eq:fourier} up to the constant factor $iy_0/(2\omega)$. So Sec.~\ref{sm:sec:transform} and Eqs.~\eqref{sm:eq:ain} and~\eqref{sm:eq:greybody} hold without change. For large $\ell$ the modes follow from the light ring at $r=r_c$. On RN its frequency $\Omega_c$ and its Lyapunov exponent $\lambda_c$ satisfy $(\lambda_c/\Omega_c)^2=1-2Q^2/r_c^2$. This ratio falls from 1 to $1/2$ for $0\le Q\le M$. So the modes fix $Q/M$ and then $M$, and Eq.~\eqref{eq:partner} carries this over to the KK black hole.

\section{Rotating black holes}\label{sm:sec:rotation}
\paragraph{Four charges.} The rotating black hole with four charges has the parameters $m_0$, $a$ and $\delta_1$ to $\delta_4$~\cite{cvetic1996,chow2014}. With $C=\prod\cosh\delta_i$, $S=\prod\sinh\delta_i$ and $E=\frac14\sum\cosh2\delta_i$ its mass is $M=m_0E$ and its angular momentum is $J=m_0a(C-S)$. The scalar wave equation separates~\cite{cvetic2020stability} and gives Eq.~\eqref{eq:radial} with
\begin{equation}
\begin{aligned}
&\mu_1 = 2\omega m_0(C-S) , \qquad \mu_3 = 2\omega m_0E , \\
&\mu_2 = \frac{2\omega m_0^2(C+S)-am}{\sqrt{m_0^2-a^2}} , \qquad \kappa = 2\omega\sqrt{m_0^2-a^2} , \\
&c+\kappa\mu_3 = m_0^2\omega^2\Big(2+\sum_{i<j}\cosh 2\delta_i\cosh 2\delta_j\Big) - a^2\omega^2 - \mathcal{A} .
\end{aligned}
\label{sm:eq:fourcharge}
\end{equation}
The last term is the eigenvalue of the spheroidal equation. It depends only on $\ell$, $m$ and $a\omega$.

\paragraph{Exchange.} The map
\begin{equation}
\begin{aligned}
\delta_1' &= \tfrac12(\delta_1+\delta_2+\delta_3-\delta_4) , & \delta_2' &= \tfrac12(\delta_1+\delta_2-\delta_3+\delta_4) , \\
\delta_3' &= \tfrac12(\delta_1-\delta_2+\delta_3+\delta_4) , & \delta_4' &= \tfrac12(-\delta_1+\delta_2+\delta_3+\delta_4)
\end{aligned}
\label{sm:eq:triality}
\end{equation}
gives $C'-S'=E$, $E'=C-S$ and $C'+S'=C+S$ and keeps the sum in Eq.~\eqref{sm:eq:fourcharge}. So it exchanges $\mu_1$ and $\mu_3$ and keeps $m_0$, $a$, $\mu_2$, $\kappa$ and $c+\kappa\mu_3$. This is Eq.~\eqref{eq:rotpartner}. Without rotation the sign of $\delta_4$ does not matter, so $\mu_2$ and $\mu_3$ can be exchanged in the same way. The three static black holes with the same modes have the masses $\mu_1/(2\omega)$, $\mu_2/(2\omega)$ and $\mu_3/(2\omega)$. The Kerr-Newman black hole has four equal $\delta_i$ and is mapped to itself. The rotating KK black hole with $(b,0,0,0)$ has the partner $(b,b,b,-b)/2$. Without rotation the signs do not matter and this partner is RN. The black hole with two charges $(\delta_1,\delta_2,0,0)$ has the partner $(\delta_1+\delta_2,\delta_1+\delta_2,\delta_1-\delta_2,\delta_2-\delta_1)/2$ and its four charges are equal in pairs up to signs.

\paragraph{Spin on Kerr.} Let $\Delta^{-s/2}\phi$ be the radial function of Teukolsky for a field of spin $s$. Then $\phi$ satisfies Eq.~\eqref{eq:radial} with $\mu_1=2M\omega-is$ and $\mu_3=2M\omega+is$. The flavor $\mu_2$ and the constant $c+\kappa\mu_3$ stay the same for $s\to-s$. So the exchange of $\mu_1$ and $\mu_3$ reverses the spin~\cite{casals2022}. The transform maps the wave of spin $-s$ that falls into the horizon with unit amplitude to the wave of spin $s$ that is outgoing at infinity. For every frequency its amplitude at infinity is
\begin{equation}
e^{-i\kappa}\;\Gamma(1+s-2i\alpha_+)\,(-2i\kappa)^{2i\alpha_+-s-1}
\label{sm:eq:kerramp}
\end{equation}
with the value of $\alpha_+$ without spin.

\paragraph{Gravitational and electromagnetic waves on Kerr-Newman.} These waves are coupled and separate after a matrix transformation~\cite{hintz2026}. For each sign $\varsigma=\pm1$ of the spin this gives one radial function $w_\varsigma(r)$. It obeys Eq.~(16) of Ref.~\cite{hintz2026}, which has an additional singular point at the zero of
\begin{equation}
h_\varsigma(r) = i\varsigma\lambda + \frac{3iM}{2Q} - \frac{2\varsigma\omega Q\,(Mr-Q^2)}{M^2-Q^2} ,
\label{sm:eq:knh}
\end{equation}
where $\lambda$ is the separation constant. Its solutions have no logarithm there. With $\xi_0=2\omega Q^2/(M^2-Q^2)$ and $\tilde r=r_-+(r_+-r_-)x$ we find
\begin{equation}
\begin{aligned}
&(r-r_-)^{2i\alpha_--(1+3\varsigma)/2}\,e^{-i\xi_0r}\left[\frac{r-r_-}{h_\varsigma}\,w_\varsigma'+\frac{i\varsigma Q}{M}\,w_\varsigma\right] \\
&\quad = \int dx\; e^{2i\omega(r-r_+)x}\,(x-1)^{-2i\alpha_+-(1-3\varsigma)/2}\,e^{-i\xi_0\tilde r}\,w_{-\varsigma}(\tilde r)
\end{aligned}
\label{sm:eq:kntransform}
\end{equation}
with the path of Sec.~\ref{sm:sec:transform}. Both functions belong to the same $\omega$, $m$ and $\lambda$. For the proof we write the equation as a system of two equations of first order. It has only the three usual singular points and the flavors $\mu_1=2M\omega-i(1+3\varsigma)/2$ and $\mu_3=2M\omega-i(1-3\varsigma)/2$, so $\varsigma\to-\varsigma$ is again the exchange of $\mu_1$ and $\mu_3$. The transform gives a system of the same type~\cite{harnad1994}. It has the same exponents as the system for $-\varsigma$ and its other two invariants are also equal for all parameters. As in Sec.~\ref{sm:sec:transform} modes are mapped to modes. The angular equations have the same $\lambda$ for both signs~\cite{destounis2026}. So both signs have the same modes. This was found numerically in Ref.~\cite{destounis2026} and proven with a Teukolsky-Starobinsky identity in Ref.~\cite{kubota2026}.

\section{Cosmological constant and acceleration}\label{sm:sec:lambda}
\paragraph{Variables.} For $\Lambda>0$ the function $\Delta$ has the zeros $r_-<r_+<r_c$ and one negative zero. We set $D=d\Delta/dr$ at $r=r_-$ and $w=1/(r-r_-)$. Then $P(w)=w^4\Delta(r_-+1/w)$ is a cubic polynomial. For the partner we use the same variable with
\begin{equation}
\frac{1}{y} = \frac{1}{y_0}\left(\frac{2\Lambda r_-^2}{3} - D\,w\right) , \qquad \frac{\tilde\Delta}{y^4} = \frac{D^2}{y_0^2}\,P(w) .
\label{sm:eq:wvariable}
\end{equation}
So the horizons $r_+$ and $r_c$ correspond to the two horizons of the partner. Its mass and charge are again given by Eq.~\eqref{eq:partner}. We split off the phases
\begin{equation}
\begin{aligned}
&\phi = w\,\exp\!\Big[i\omega\!\int\! dw\,\frac{\rho^2}{P}\Big]\,\psi(w) , \qquad \rho = 1+r_-w , \\
&\tilde\phi = \frac1y\,\exp\!\Big[i\omega\!\int\! dw\,\frac{k}{P}\Big]\,\chi(w) , \qquad k = \rho^2-\frac{r_-^2}{D}\,P' .
\end{aligned}
\label{sm:eq:dsphases}
\end{equation}

\paragraph{Scalar wave.} The scalar field with the mass term $V/3$ satisfies Eq.~\eqref{sm:eq:axial} without the last two terms in the first line and without $W$. Both equations take the form $P\psi''+A\psi'+B\psi=0$. For RN we find
\begin{equation}
A = P' + 2i\omega\rho^2 , \qquad B = 2i\omega r_-\rho + D\,w - \frac{2\Lambda r_-^2}{3} - \ell(\ell+1) .
\label{sm:eq:ab}
\end{equation}
The transform is
\begin{equation}
\psi(w) = \int dw'\,(w-w')^{-\nu}\,\chi(w') , \qquad \nu = 1 + \frac{2i\omega r_-^2}{D} .
\label{sm:eq:euler}
\end{equation}
For any cubic $P$, quadratic $A$ and linear $B$ this function solves the equation with $A$ and $B$ if $\chi$ solves the equation with
\begin{equation}
\tilde A = A + (1-\nu)P' , \qquad \tilde B = B + (1-\nu)\Big(A'-\frac{\nu}{2}P''\Big)
\label{sm:eq:abtilde}
\end{equation}
and if $\nu(\nu+1)P'''/6-\nu A''/2+B'=0$. Equation~\eqref{sm:eq:abtilde} is the equation of the partner and the last condition gives $\nu$. Integral transforms of this kind are known for Heun's equation~\cite{takemura2009}.

\paragraph{Modes.} The path starts at the value of $w$ that belongs to $r_c$. Where the integral does not converge it is defined by analytic continuation. Waves that leave through the cosmological horizon are mapped to such waves and $\psi$ is regular at $r_+$ if and only if $\chi$ is regular there. So modes are mapped to modes. Equation~\eqref{sm:eq:greybody} holds with the denominators $(1-\exp(-\omega/T_+))(1-\exp(-\omega/T_c))$.

\paragraph{Gravitational and electromagnetic waves.} With $\zeta=(1+q/y)^{1/2}\chi$ the map is
\begin{equation}
\begin{aligned}
&\frac{1}{\rho}\,\frac{d^2}{dw^2}\left(\rho^2\psi\right) = \int dw'\,(w-w')^{-\nu-1}\,H(w') , \\
&\Big(1+\frac qy\Big)H = \left[y_0\Big(1+\frac qy\Big)-\frac{2Mr_-}{y}\right]\zeta' \\
&\qquad\qquad + \frac{r_-}{y_0}\left[D(\lambda-2M)+4i\omega r_-(2Q^2-Mr_-)\right]\zeta .
\end{aligned}
\label{sm:eq:dsmap}
\end{equation}
The function $v=\rho^2\psi$ satisfies $p_2v''+p_1v'+p_0v=0$ with the polynomials
\begin{equation}
\begin{aligned}
&p_2 = \rho P , \qquad p_1 = \rho A - 4r_-P , \\
&p_0 = \frac{6(r_-^2P-Q^2w^2)}{\rho} - 2r_-A + \rho B + (8M-\lambda)\,w .
\end{aligned}
\label{sm:eq:pcoeff}
\end{equation}
The function $g=\rho H'+(1-\nu)r_-H$ then has to satisfy
\begin{equation}
\begin{aligned}
&p_2\,g''' + (n\,p_2'+p_1)\,g'' + \left[\tbinom n2\,p_2''+n\,p_1'+p_0\right]g' \\
&\quad + \left[\tbinom n3\,p_2'''+\tbinom n2\,p_1''+n\,p_0'\right]g = 0
\end{aligned}
\label{sm:eq:gthird}
\end{equation}
with $n=4-\nu$. The equation of the partner implies Eq.~\eqref{sm:eq:gthird} for all values of the parameters. At both horizons Eq.~\eqref{sm:eq:dsmap} differs from Eq.~\eqref{sm:eq:euler} only by the constant factor $D/\nu$. So modes are again mapped to modes and the relation between the greybody factors stays the same.

\paragraph{Negative $\Lambda$.} Equations~\eqref{sm:eq:wvariable} to~\eqref{sm:eq:gthird} also hold for $\Lambda<0$. But the usual modes then vanish at $r=\infty$, which is a regular point of the radial equation. The transform does not keep this condition.

\paragraph{Acceleration.} The accelerating RN and KK black holes are the dilaton C-metrics~\cite{dowker1994} with the couplings 0 and $\sqrt3$. We use $y=-1/(Ar)$ and $x=\cos\theta$ with the acceleration $A$ and set $a=r_+A$, $b=r_-A$ and $g(y)=(1-y^2)(1+ay)(1+by)$. A massless scalar field separates. With $w=1/(y+1/b)$ and $P(w)=w^4g$ the radial equation is $(P\psi')'+[P''/6+\lambda+(\omega/A)^2k/P]\psi=0$ and RN has $k=w^4$. We split off phases as in Eq.~\eqref{sm:eq:dsphases}. For any cubic polynomial $P=p_3w^3+p_2w^2+p_1w+p_0$ the transform~\eqref{sm:eq:euler} with $\nu=1+2i\omega/(Ap_3)$ then leads to the same equation with $k=(p_1^2-4p_0p_2-4p_0p_3w)/p_3^2$. This is the equation of the KK black hole up to a linear change of $w$. The angular equation is the same equation in $x$ with $-m^2$ in place of $(\omega/A)^2$. For $m=0$ it does not contain $k$, so both black holes have the same $\lambda$ and the same modes. For $m\neq0$ they need different conical angles. The partner has $b'=4ab(a-b)/[(a-b)^2+4a^2b^2]$ and the same cross ratio of the zeros of $g$. Its acceleration follows from $1/T_+'=1/T_+-1/T_-$. It exists for $AQ^2<(M^2-Q^2)^{1/2}$. For $\Lambda>0$ we set $u=1/r$ and $G(u)=u^4\Delta(1/u)$. The scalar equation of RN is then $(G\psi')'+[G''/6+\omega^2/G-\ell(\ell+1)-1/3]\psi=0$. A linear change of $u$ turns $G$ into $-g$ up to a constant factor. So RN-de Sitter and accelerating RN black holes have the same radial equation with different values of $\lambda$.

\section{Strings, branes and zero temperature}\label{sm:sec:branes}
\paragraph{Limit $Q\to M$.} We set $x=y/y_0$ and $b=4\Lambda M^2/3$. For $Q\to M$ the second line of Eq.~\eqref{sm:eq:axial} becomes
\begin{equation}
\begin{aligned}
&\left[x(x-1-bx^2)\,\tilde\phi'\right]' \\
&\quad + \left[\frac{4M^2\omega^2x^2}{x-1-bx^2} + \frac{9}{4x} - \frac{\ell_5(\ell_5+2)}{4} - \frac{3b}{4}\,x\right]\tilde\phi = 0
\end{aligned}
\label{sm:eq:qmlimit}
\end{equation}
with $\ell_5=2\ell-1$ for the gravitational wave and $\ell_5=2\ell+1$ for the electromagnetic wave. With $x=R^2/(4M)^2$ this describes the gravitational vector modes of a five-dimensional black hole with the metric function $1-(4M)^2/R^2-\Lambda R^2/12$. This is the Schwarzschild black hole for $\Lambda=0$~\cite{han2026} and the Schwarzschild-de Sitter black hole for $\Lambda>0$. For the scalar wave $\ell_5=2\ell$, the term $9/(4x)$ is absent and the last term is $-bx$. Waves with the same $\ell_5$ have the same frequencies, as is known for extremal RN~\cite{onozawa1996}. For $Q>M$ the number $y_0$ is imaginary and RN-de Sitter has no real partner.

\paragraph{Zero temperature.} Now we take a massless scalar on a black hole, string or brane with $T=0$ and the charges $Q_i$. The transverse space has $n+2$ dimensions and the radius $\rho$. With $\phi=\rho^{-n/2}u$ all these metrics give
\begin{equation}
\frac{d^2u}{d(\ln\rho)^2} + \left[\omega^2\rho^2\prod_i\left(1+\frac{Q_i}{\rho^n}\right) - \left(\ell+\frac n2\right)^2\right]u = 0 .
\label{sm:eq:zerot}
\end{equation}
Here $n=1$ for 4D black holes and 5D strings, $n=2$ for 5D black holes and 6D strings, $n=3$ for the M5-brane and the D4-brane, $n=4$ for the D3-brane and $n=6$ for the M2-brane, the D1-brane and the fundamental string. We write $\rho$ as a power of $\exp(\tau)$ so that the bracket contains only terms between $\exp(2\tau)$ and $\exp(-2\tau)$. An end where $\exp(\pm2\tau)$ dominates holds one flavor and an end where $\exp(\pm\tau)$ dominates holds none. This is the count in Table~\ref{tab:cases}. The exchange of the two ends is an inversion of $\rho$~\cite{cvetic2020inversion,gubser1998}. The partner has
\begin{equation}
\begin{aligned}
&\text{4D, four charges:} & Q_i' &= \sqrt{Q_1Q_2Q_3Q_4}\,/Q_i , & \ell' &= \ell , \\
&\text{5D hole and 5D string:} & Q_i' &= \sqrt{Q_1Q_2Q_3}\,/(2Q_i) , & \ell' &= \ell/2 , \\
&\text{M2 and M5, D1 and D4:} & Q' &= \sqrt{Q}\,/8 , & \ell' &= \ell/2 .
\end{aligned}
\label{sm:eq:inversion}
\end{equation}
The D3-brane and the 6D string with two charges are mapped to themselves.

\paragraph{Five dimensions.} The 5D black hole with three charges has the horizon radius $\rho_0$ and the boosts $\delta_1$, $\delta_2$ and $\delta_3$. The transform~\eqref{sm:eq:general} relates it to the 4D black hole with four charges and $T=0$ if
\begin{equation}
\rho_0 = 4\,(Q_1Q_2Q_3Q_4)^{1/4} , \qquad e^{2\delta_3} = \sqrt{\frac{Q_1Q_2}{Q_3Q_4}} , \qquad \ell_5 = 2\ell .
\label{sm:eq:fivemap}
\end{equation}
The other two boosts follow by permutation of $Q_1$, $Q_2$ and $Q_3$. The 6D black string with three charges has the same wave equation if the wave does not move along the string.

\paragraph{Rotation in five dimensions.} We take the 5D black hole with two equal spins $a$~\cite{myers1986,murata2008} and use $x=\rho^2$ and $D=x^2-\rho_0^2x+\rho_0^2a^2$. A scalar wave with the angular momentum $\ell_5=2\ell$ and the azimuthal number $m$ between $-\ell$ and $\ell$ satisfies
\begin{equation}
\begin{aligned}
&(D\,\phi')' + \left[\frac{N(x)}{4D} - \ell(\ell+1)\right]\phi = 0 , \\
&N = \omega^2x^3 + \rho_0^2\,a\omega\,(a\omega-4m)\,x + 4\rho_0^2a^2m^2 .
\end{aligned}
\label{sm:eq:myersperry}
\end{equation}
Its two flavors are
\begin{equation}
\mu_1 = \frac{\omega\rho_0}{2} , \qquad \mu_2 = \frac{\omega\rho_0^2-4am}{2\sqrt{\rho_0^2-4a^2}} .
\label{sm:eq:mpflavors}
\end{equation}
Only $\mu_2$ contains the azimuthal number, so $\mu_1$ can move into the tail of a 4D black hole. The partner is the rotating 4D black hole with four charges and $T=0$ where one charge has the opposite sign. The charges follow from Eq.~\eqref{sm:eq:fivemap} and the angular momentum is $J=\rho_0a/16$. We checked this for the 5D black hole without charge and with one charge. With two different spins both flavors contain an azimuthal number and there is no partner in flat space.

\paragraph{Other dimensions.} The BTZ black hole~\cite{banados1992} has the two flavors of the horizons but no tail, so there is nothing to exchange. For a round black hole in $D\ge6$ dimensions the coefficients of the wave equation are polynomials of degree $D-2$ in $r$, or of degree $(D-1)/2$ in $r^2$ if $D$ is odd. The transformed equation has this order and is not a radial wave equation.

\section{Gravitational waves with charge and spin}\label{sm:sec:chargespin}
\paragraph{Short waves.} On a rotating black hole with four charges the gravitational waves are coupled to four vector fields, three dilatons and three axions. Separated equations are known for Kerr-Newman~\cite{hintz2026} and for the gravitational waves on the rotating KK black hole~\cite{dias2026} but not for all of these 16 waves. We therefore take waves in the equatorial plane that are much shorter than the black hole. At leading order they all have the frequency $m\Omega_c$ with the angular velocity $\Omega_c$ of the light ring. It is the same for both black holes because their scalar waves have the same modes. At the next order the vector fields $F^{(i)}$ of the black hole mix the waves. The action to second order in the waves gives
\begin{equation}
\begin{aligned}
&\text{even:} \quad \delta\omega = \pm\frac{f_i}{k^t} , \qquad f_i = e^{\vec a_i\cdot\vec\varphi/2}\,F^{(i)}_{ab}\,k^a\,e_r^{\,b} , \\
&\text{odd:} \quad\; \delta\omega = \pm\frac{f_1+f_2+f_3+f_4-2f_i}{2\,k^t} .
\end{aligned}
\label{sm:eq:shifts}
\end{equation}
Even and odd refer to the reflection at the equatorial plane. Here $k$ is the tangent of the light ring, $e_r$ is the radial unit vector and the exponential is the coupling of $F^{(i)}$ to the dilatons if all four charges are electric. For RN this agrees with Eq.~\eqref{sm:eq:axial}. At the light ring we find
\begin{equation}
\frac{f_i}{k^t} = -\frac{\sqrt{\Delta}}{W}\,\frac{\partial\ln\Omega_c}{\partial\delta_i} , \qquad W = \prod_{i=1}^{4}\left(r+2m_0\sinh^2\delta_i\right)^{1/2}
\label{sm:eq:fi}
\end{equation}
with $\Delta=r^2-2m_0r+a^2$. The radial equation of the scalar wave fixes $\Omega_c$ and $\sqrt\Delta/W$ at the light ring. So both are the same for the partner and the $f_i$ transform like the $\delta_i$ in Eq.~\eqref{sm:eq:triality}. This exchanges the two lines of Eq.~\eqref{sm:eq:shifts}. The even waves on one black hole therefore have the same frequencies as the odd waves on the other one and vice versa. We have no proof beyond this order.

\section{Pure gravity in five dimensions}\label{sm:sec:fived}
\paragraph{Black holes.} The KK theory is pure gravity in five dimensions. It also contains RN if the electric and magnetic charges are equal because the dilaton is then constant~\cite{gibbons1988}. With rotation the black holes with $(b,0,0,0)$ and $(b,b,b,-b)/2$ in Sec.~\ref{sm:sec:rotation} have the metrics of the rotating KK black holes with electric charge and with equal electric and magnetic charge~\cite{larsen2000}.

\paragraph{Five polarizations.} A gravitational wave in five dimensions has five polarizations. Two of them are the waves of Sec.~\ref{sm:sec:grav}. For the other three we rotate the vector field on RN by 45 degrees. The dilaton then couples to the axial waves like an axion and a constant rotation decouples the three waves. They obey the first line of Eq.~\eqref{sm:eq:axial} with $\Lambda=0$ and $\lambda=6M+\sigma$ where
\begin{equation}
\sigma^3 + 4M\sigma^2 - \left[12M^2+8(2\ell^2+2\ell-1)Q^2\right]\sigma - 16(2\ell+1)^2MQ^2 = 0 .
\label{sm:eq:cubic}
\end{equation}
On the KK black hole the other three waves are polar. They decouple with the roots $\beta$ of a cubic equation~\cite{pope2024}, which becomes Eq.~\eqref{sm:eq:cubic} for $\beta=-8(\ell-1)(\ell+2)M/(\sigma+6M)$. To compare the modes we solved the linearized Einstein equations in five dimensions for $\ell=2$ and $\ell=3$. The modes agree with those from Eq.~\eqref{sm:eq:cubic} but we have no proof yet. For $Q=M$ they are the scalar and tensor modes of the Schwarzschild black hole in five dimensions and agree with the published ones~\cite{han2026}.

\paragraph{Rotation.} The 5D black hole with two equal spins has gravitational waves with a single component~\cite{murata2008}. Their azimuthal number is $m=\pm(j+2)$ for the angular momentum $j$. They obey Eq.~\eqref{sm:eq:myersperry} with $\ell=|m|-1$, so the transform applies to them as well. The equation of the partner is then a prediction for waves with polarization on the rotating 4D black hole.

\section{Origin in string theory}\label{sm:sec:strings}
\paragraph{Branes.} We take type IIA string theory on a six-torus $T^2\times T^2\times T^2$. The black holes of Sec.~\ref{sm:sec:rotation} then carry the charges of $N_1$ D0-branes and of three stacks with $N_2$, $N_3$ and $N_4$ D4-branes. Each stack fills two of the three tori. In M-theory there is one more circle $S^1$. The D4-branes become M5-branes that also fill $S^1$ and the D0-branes become momentum along $S^1$~\cite{klebanov1996}. So the M5-branes intersect along $S^1$. The numbers follow from $m_0\sinh2\delta_i=4N_im_i$, where $m_i$ is the mass of one brane or one unit of momentum. Antibranes count with a minus sign. The KK black hole has only D0-branes and for RN all four charges are equal up to signs. A reduction on one circle of torus 1, three T-dualities and one S-duality lead to type IIB string theory on $S^1\times\tilde S^1\times T^4$ with the charges of Ref.~\cite{cvetic1996}. Table~\ref{sm:tab:charges} lists the branes.

\begin{table}[!htbp]\centering\footnotesize
\caption{The four charges. The number $N_i$ belongs to the boost $\delta_i$. In type IIB string theory $T^4$ comes from tori 2 and 3 and $\tilde S^1$ from one circle of torus 1.}
\label{sm:tab:charges}
\setlength{\tabcolsep}{4pt}
\begin{tabular}{lllp{4.7cm}}
\toprule
Number & Type IIA on $T^2\times T^2\times T^2$ & M-theory on $S^1\times T^2\times T^2\times T^2$ & Type IIB on $S^1\times\tilde S^1\times T^4$\\
\midrule
$N_1$ & D0-branes & Momentum along $S^1$ & Momentum along $S^1$\\
$N_2$ & D4-branes on tori 1 and 2 & M5-branes on $S^1$ and tori 1 and 2 & Strings wound around $S^1$\\
$N_3$ & D4-branes on tori 2 and 3 & M5-branes on $S^1$ and tori 2 and 3 & Kaluza-Klein monopoles on $S^1\times T^4$ with the fiber $\tilde S^1$\\
$N_4$ & D4-branes on tori 1 and 3 & M5-branes on $S^1$ and tori 1 and 3 & NS5-branes on $S^1\times T^4$\\
\bottomrule
\end{tabular}
\end{table}

\paragraph{Boosts.} On $S^1$ the sum $\delta_1+\delta_2$ boosts the left moving modes of the type IIB string and the difference $\delta_1-\delta_2$ boosts the right moving modes~\cite{sen1995}. On $\tilde S^1$ the same holds for $\delta_3$ and $\delta_4$. We find
\begin{equation}
\begin{aligned}
&\delta^L_1=\delta_1+\delta_2 , \quad \delta^R_1=\delta_1-\delta_2 , \quad \delta^L_2=\delta_3+\delta_4 , \quad \delta^R_2=\delta_3-\delta_4 , \\
&2(C-S)=\cosh\delta^L_1\cosh\delta^R_2+\cosh\delta^L_2\cosh\delta^R_1 , \\
&2(C+S)=\cosh\delta^L_1\cosh\delta^L_2+\cosh\delta^R_1\cosh\delta^R_2 , \\
&2E=\cosh\delta^L_1\cosh\delta^R_1+\cosh\delta^L_2\cosh\delta^R_2 .
\end{aligned}
\label{sm:eq:boosts}
\end{equation}
So the three flavors in Eq.~\eqref{sm:eq:fourcharge} are the three ways to pair the four boosts. The map~\eqref{sm:eq:triality} exchanges $\delta_1^R$ and $\delta_2^R$. For RN with $(b,b,b,-b)/2$ we have $\delta_1^L=\delta_2^R=b$ and $\delta_1^R=\delta_2^L=0$. The exchange gives $\delta_1^L=\delta_1^R=b$ and $\delta_2^L=\delta_2^R=0$. Half the sum and half the difference are then $\delta_1=b$ and $\delta_2=\delta_3=\delta_4=0$. This is the KK black hole, which has momentum along $S^1$ but no M5-branes.

\paragraph{Symmetry group.} T-duality mixes momentum and winding on $S^1$ and $\tilde S^1$ and forms the group $\mathrm{SO}(2,2)$. For fields that do not depend on time, time works like a third circle and the group becomes $\mathrm{SO}(3,3)$. In the remaining three dimensions vector fields are equivalent to scalars and the theory has the symmetry group $\mathrm{SO}(4,4)$~\cite{chow2014}. It acts on fields and charges and not on the directions of spacetime. The subgroup that keeps flat space at infinity has one factor $\mathrm{SO}(2,2)$ for the left and one for the right moving modes. They contain the boosts. The map~\eqref{sm:eq:triality} conjugates the boosts with a rotation of the right moving modes by 90 degrees. This rotation turns mass into NUT charge. The angular momentum of Kerr is a dipole of NUT charge, so $M$ and $J/a$ trade places in Eq.~\eqref{eq:rotpartner}.

\paragraph{String.} A massless closed string with polarization along $T^4$ is a scalar wave. For $\omega r\ll\ell$ its equation has the symmetry $\mathrm{SL}(2)\times\mathrm{SL}(2)\times\mathrm{SU}(2)$ of AdS$_3\times S^2$~\cite{cvetic1997}. The three groups belong to the left movers, the right movers and the rotations of space. Each group has one conserved vector and the three vectors have the same length. We write them as bilinears in eight variables $\xi_{abc}$ with one index $\pm$ for each group. Their squares are then the same operator $L^2$. Energy, momentum along $S^1$ and helicity fix one component of each vector to $i\mu_1$, $i\mu_2$ and $i\mu_3$. Only one other bilinear $Y$ commutes with these components. With $x_{ab}=\xi_{ab+}$ and $N=\sum x_{ab}\,\partial_{ab}$ we have
\begin{equation}
\begin{aligned}
&[\xi_{abc},\,\xi_{-a\,-b\,-c}]=-abc , \qquad Y=\tfrac12\sum_{a,b,c}\xi_{abc}\,\xi_{-a\,-b\,-c}=\sum_{a,b}ab\,x_{ab}\,\partial_{ab} , \\
&L^2=\tfrac14N(N+2)-(x_{++}x_{--}-x_{+-}x_{-+})(\partial_{++}\partial_{--}-\partial_{+-}\partial_{-+}) .
\end{aligned}
\label{sm:eq:oscillators}
\end{equation}
These operators generate the Hahn algebra~\cite{frappat2019}. Equation~\eqref{eq:radial} takes the exact form
\begin{equation}
\begin{aligned}
&\Big[L^2+\frac{i\kappa}{2}\,Y+c+\kappa\mu_3\Big]\psi=0 , \\
&\psi=x_{+-}^{\,i(\mu_1+\mu_3)-1}\;x_{-+}^{\,i(\mu_2+\mu_3)-1}\;x_{--}^{\,-i(\mu_1+\mu_2)}\,\sum_{n=0}^{\infty}a_n\left(\frac{x_{++}x_{--}}{x_{+-}x_{-+}}\right)^{n}
\end{aligned}
\label{sm:eq:lyform}
\end{equation}
with the coefficients $a_n$ of Eq.~\eqref{eq:leaver} and $(z-1)/z=x_{++}x_{--}/(x_{+-}x_{-+})$. The term with $Y$ is the effect of flat space.

\paragraph{Gauge theory.} The bilinears in $\xi_{++c}$ and $\xi_{--c}$ and those in $\xi_{+-c}$ and $\xi_{-+c}$ form two spins $\mathbf L_+$ and $\mathbf L_-$, one for each horizon. The first two charges fix their lengths to $\mathbf L_\pm^2=-\alpha_\pm^2-1/4$. The vector of the rotations is $\mathbf L_++\mathbf L_-$. Its component in the direction $\mathbf n$ of the motion in flat space is $i\mu_3$ and we have $Y=2\mathbf n\cdot(\mathbf L_+-\mathbf L_-)$. So Eq.~\eqref{sm:eq:lyform} describes two spins in a field. We write it together with a vector $\mathbf{\Phi}$ as
\begin{equation}
\begin{aligned}
&\Big[(\mathbf L_+ + \mathbf L_-)^2+i\kappa\,\mathbf n\cdot(\mathbf L_+ - \mathbf L_-)+c+\kappa\mu_3\Big]\psi=0 , \\
&\mathbf{\Phi}=\frac{\mathbf L_+}{z-1}+\frac{\mathbf L_-}{z}+i\kappa\,\mathbf n .
\end{aligned}
\label{sm:eq:spins}
\end{equation}
For short waves the spins are classical vectors and $\mathbf{\Phi}^2=-p^2$, where $p$ is the momentum conjugate to $z$. This is the curve of SU(2) gauge theory with three flavors in Sec.~10.6 of Ref.~\cite{gaiotto2013}. The masses there are $\alpha_-$, $\alpha_+$ and $\mu_3$ and the scale is $\kappa$. So $\mathbf{\Phi}$ is the Higgs field of the Hitchin system of this theory. It takes values in the Lie algebra of the rotation group.

\paragraph{Instantons.} Without the field the length $L$ of $\mathbf L_++\mathbf L_-$ is conserved. Perturbation theory in the field gives
\begin{equation}
\begin{aligned}
&-(c+\kappa\mu_3)=L(L+1)+\frac{\kappa\,\mu_1\mu_2\mu_3}{L(L+1)}+\kappa^2\big[F(L)-F(L+1)\big]+\cdots , \\
&F(L)=\frac{(L^2+\mu_1^2)(L^2+\mu_2^2)(L^2+\mu_3^2)}{2L^3(4L^2-1)} .
\end{aligned}
\label{sm:eq:instantons}
\end{equation}
A solution of Eq.~\eqref{eq:radial} gets the factor $\exp(2\pi iL)$ on a path around both horizons, which defines $L$ for all $\kappa$. Each instanton gives one power of the scale, so the order $\kappa^k$ is the contribution of $k$ instantons. The Nekrasov partition function gives the same dependence on $L$ for $k=1$ and $k=2$. So the instantons count how often the string couples to flat space.

\paragraph{Exchange.} A permutation of the three groups is a linear map of $\xi$ that keeps $L^2$ and $Y$ and permutes the flavors. We regard the groups as complex because $\omega$ is complex. The constant $c+\kappa\mu_3$ is the same for both black holes. So the exchange of the first and the third index turns Eq.~\eqref{sm:eq:lyform} into the equation of the partner. It replaces $x_{-+}$ and $x_{--}$ by their momenta and acts on $\psi$ as a Fourier transform. Without rotation any of the three groups can be the one that rotates space, so up to three static black holes share their modes.

\paragraph{Position and momentum.} The phase of the time coordinate $v$ gives $\phi=\exp(-i\kappa z)\,(z-1)^{-i\alpha_+}\,z^{i\alpha_-}\,\psi$. With $\bar z=2z-1$ and $\bar x=-(i/\kappa)\,d/dz-1$ Eq.~\eqref{eq:radial} takes the exact form
\begin{equation}
\begin{aligned}
&\bar z\bar x^2\bar z-\bar z^2-\bar x^2-\frac{2}{\kappa}\big[\mu_1(\bar z\bar x+\bar x\bar z)+2\mu_2\bar x+2\mu_3\bar z\big] \\
&\quad +1+\frac{4}{\kappa^2}\left(\mu_1^2-c-\kappa\mu_3\right)=0 , \qquad [\bar z,\bar x]=\frac{2i}{\kappa} .
\end{aligned}
\label{sm:eq:symmetric}
\end{equation}
For short waves the two variables commute and this is Eq.~\eqref{eq:curve}. The commutator gives $\bar z\bar x^2\bar z=\bar x\bar z^2\bar x$. So the exchange of position and momentum exchanges $\mu_2$ and $\mu_3$ and changes nothing else. The transform~\eqref{eq:fourier} carries it out. Without rotation Eq.~\eqref{eq:radial} contains only $\alpha_-^2$, so $\mu_1$ and $\mu_2$ can trade names. We take $\mu_2=2\omega m_0(C-S)$ as in Eq.~\eqref{eq:rn}. With Eq.~\eqref{sm:eq:boosts} the wave equation is then
\begin{equation}
\frac{4\ell(\ell+1)}{\kappa^2}+\det\begin{pmatrix}
1 & \cosh\delta^L_1 & -\bar z & \cosh\delta^R_2 \\
\cosh\delta^L_1 & 1 & \cosh\delta^R_1 & -\bar x \\
-\bar z & \cosh\delta^R_1 & 1 & \cosh\delta^L_2 \\
\cosh\delta^R_2 & -\bar x & \cosh\delta^L_2 & 1
\end{pmatrix}=0
\label{sm:eq:determinant}
\end{equation}
with the order of the operators from Eq.~\eqref{sm:eq:symmetric}. The determinant stays the same if rows and columns 1 and 2 trade places and 3 and 4 trade places. This exchanges $\bar z$ with $\bar x$ and $\delta_1^R$ with $\delta_2^R$. So an exchange of the right moving boosts has the same effect as an exchange of position and momentum. The exchange of the second and the third index in Eq.~\eqref{sm:eq:lyform} leads to the same partner. It gives $a_n'=a_n\,(1-i\mu_1-i\mu_2)_n/(1-i\mu_1-i\mu_3)_n$ with $(x)_n=\Gamma(x+n)/\Gamma(x)$. In the variable $(z-1)/z$ this is a transform with a power as its kernel and not the exponential of Eq.~\eqref{eq:fourier}. A mode is unique, so both transforms agree on modes up to a factor.

\paragraph{Limits.} The dualities of string theory act at fixed $r$. If they act on the black hole and on the string at once Eq.~\eqref{eq:radial} stays the same. A new radial coordinate keeps $\alpha_+$, $\alpha_-$ and $\mu_3$. So the duality needs an integral transform such as Eq.~\eqref{eq:fourier}. The derivation holds for scalar waves at low energy. The rotation has the entries 0 and $\pm1/2$ in the basis of integer charges, so in general it is not a symmetry of the full string theory. A massless closed string has one left and one right polarization. In agreement with this the shifts in Eq.~\eqref{sm:eq:shifts} are the 16 sums
\begin{equation}
\delta\omega=\frac{\sqrt{\Delta}}{W}\left(\pm\frac{\partial}{\partial\delta^L_a}\pm\frac{\partial}{\partial\delta^R_b}\right)\ln\Omega_c , \qquad a,b=1,2 ,
\label{sm:eq:sixteen}
\end{equation}
of a left and a right part. The map~\eqref{sm:eq:triality} exchanges the two right parts.

\section{Numerical checks}\label{sm:sec:numerics}
We verified the identities of Secs.~\ref{sm:sec:modes} to~\ref{sm:sec:strings} with computer algebra. We also computed quasinormal frequencies from the radial equations of both black holes. Table~\ref{sm:tab:numerics} gives examples. The relative difference is below $10^{-33}$ and for the polar waves on the KK black hole below $10^{-14}$. Equation~\eqref{sm:eq:greybody} and its version for $\Lambda>0$ hold with a relative accuracy of $10^{-31}$ at real frequencies. For Kerr with $a=0.68M$ and $s=\ell=m=2$ the transform of the mode with spin $-s$ agrees with the mode with spin $s$ to $10^{-22}$. Equation~\eqref{sm:eq:kntransform} was tested at a complex frequency that is not a mode and holds to $10^{-11}$. The code is available from the author on request.

\begin{table}[!htbp]\centering\footnotesize
\caption{Lowest quasinormal frequencies that agree for the black hole and its partner. The units are $m_0=1$ for the rotating KK black hole and $M=1$ for RN. The partner of the 5D black hole has $Q_i=1$ and $J=1/4$.}
\label{sm:tab:numerics}
\begin{tabular}{llccl}
\toprule
Black hole & Wave & $\ell$ & $m$ & Frequency\\
\midrule
Rotating KK, $b=1$, $a=0.6$ & Scalar & 1 & 1 & $0.255156941650-0.060060270401i$\\
RN, $Q^2=0.75$, $\Lambda=0.03$ & Scalar & 1 & & $0.311492870853-0.087761244044i$\\
RN, $Q^2=0.75$, $\Lambda=0.03$ & Gravitational & 2 & & $0.366246338275-0.081470362485i$\\
RN, $Q^2=1$, $\Lambda=0.03$ & Gravitational & 2 & & $0.394226284483-0.077428756446i$\\
Accelerating RN, $Q^2=0.75$, $A=0.05$ & Scalar & 1 & 0 & $0.343271826857-0.097818149575i$\\
5D, $\rho_0=4$, equal spins $a=1$ & Scalar & 1 & 1 & $0.419889511082-0.086962258164i$\\
5D, $\rho_0=4$, equal spins $a=1$ & Gravitational & 1 & 2 & $0.471037952526-0.087001404747i$\\
RN, $Q^2=0.75$, $\Lambda=0$ & Polar on KK & 2 & & $0.378092153738-0.089314374226i$\\
RN, $Q^2=0.75$, $\Lambda=0$ & Polar on KK & 2 & & $0.492047865891-0.092630451829i$\\
RN, $Q^2=0.75$, $\Lambda=0$ & Polar on KK & 2 & & $0.724484889761-0.103092363973i$\\
\bottomrule
\end{tabular}
\end{table}

\end{document}